\documentclass[aps,physrev,reprint,superscriptaddress,floatfix]{revtex4-2}

\usepackage{graphicx}
\usepackage{dcolumn}
\usepackage{bm}
\usepackage{amsmath}
\usepackage[colorlinks=true, allcolors=blue]{hyperref}
\usepackage[utf8]{inputenc}
\usepackage{textgreek}

\newcommand{\figref}[2]{\hyperref[#1]{Fig.~\ref*{#1}\if\relax\detokenize{#2}\relax\else(#2)\fi}}
\newcommand{\eqnref}[2]{\hyperref[#1]{Eq.~(\ref*{#1}#2)}}
\newcommand{\tabnref}[2]{\hyperref[#1]{Table~\ref*{#1}#2}}
\newcommand{\secref}[2]{\hyperref[#1]{Sec.~\ref*{#1}#2}}
\begin{document}


\title{Quantifying Electronic, Thermal, and Photonic Contributions to the Spatiotemporal Dynamics of Amorphous Silicon Thin Films}

\author{Anton Kyrylenko}
 \email {Contact author: akyrylenk@bnl.gov}
\affiliation{Physics Department, Graduate Center, City University of New York, New York, NY 10016 USA}
\affiliation{Photonics Initiative, Advanced Science Research Center, City University of New York, New York, NY 10031 USA}
\author{Matthew Y. Sfeir}
 \email {Contact author: msfeir@gatech.edu}
\affiliation{Physics Department, Graduate Center, City University of New York, New York, NY 10016 USA}
\affiliation{Photonics Initiative, Advanced Science Research Center, City University of New York, New York, NY 10031 USA}
\affiliation{Schools of Chemistry \& Biochemistry and Materials Science \& Engineering, Georgia Institute of Technology, Atlanta, Georgia 30332 USA}

\date{\today}

\begin{abstract}
Understanding the microscopic optoelectronic properties of amorphous semiconductors is essential to improve their applicability in photovoltaic and photoelectrochemical devices. Time-resolved optical methods can provide high-throughput, contactless probing of charge carrier relaxation and transport by detecting transient changes in a material's optical constants. However, amorphous semiconductors in the thin film limit pose several challenges that preclude a straightforward interpretation of transient data since they exhibit enhanced thermal effects due to non-radiative decay of charge carriers and electromagnetic interference effects that modulate the initial carrier distribution. Here, we use hydrogenated amorphous silicon (a-Si:H) as a model system to develop a transferable model capable of separating electronic, thermal, and photonic contributions to the ultrafast optical response of amorphous semiconductor films. In addition to carrier recombination, our model accounts for progressive carrier localization in time and thermally driven changes to electronic structure near the absorption edge, allowing us to properly extract the temporal and depth-resolved evolution of charge carriers. We use this approach to quantify the carrier dynamics in a 233~nm thin film with strong interference effects and determine that both higher-order recombination and carrier diffusion lead to homogenization of carrier density within 100~ps. This addresses long-standing uncertainties concerning the dominant order and rate of recombination in a-Si:H films.

\end{abstract}

\maketitle
\section{Introduction}

\begin{figure*}
    \centering
    \includegraphics[width=1\linewidth]{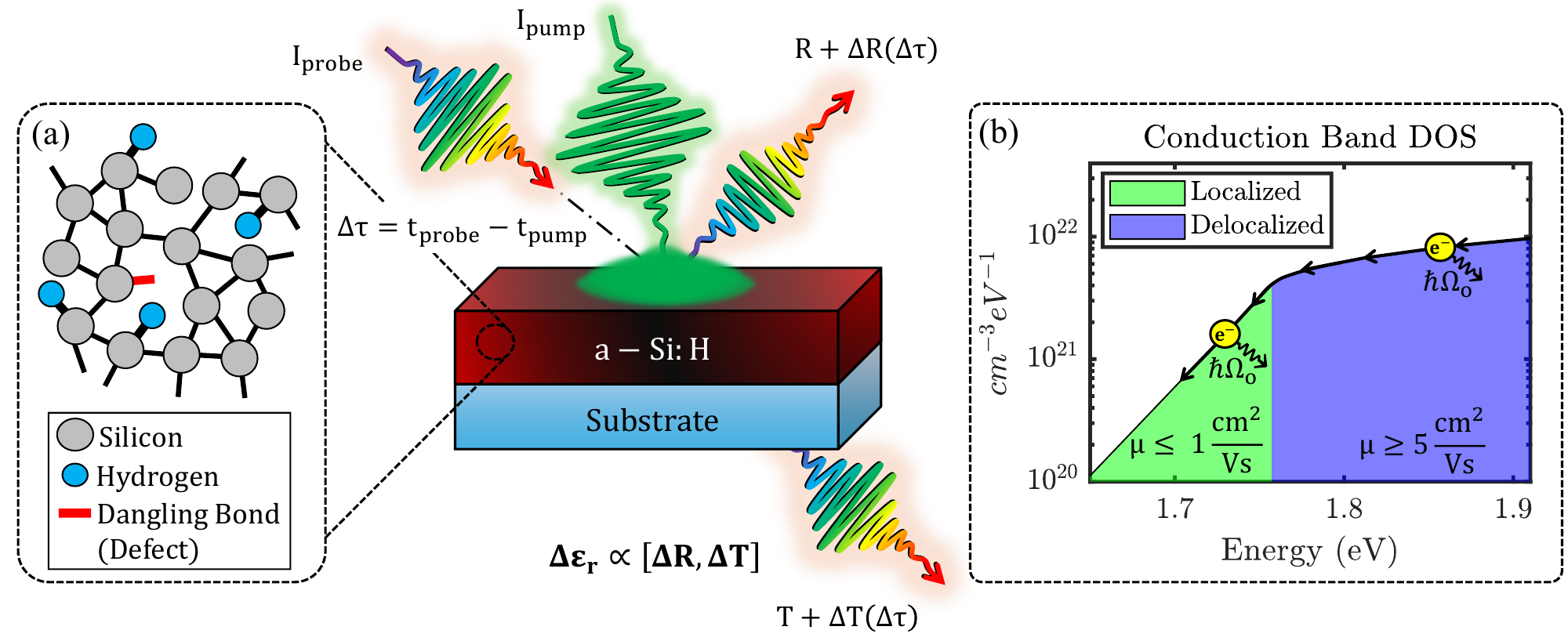}
    \caption{Schematic of the pump-probe experiment, where the active layer (a-Si:H) is injected with photoexcited carriers by a high-intensity, single-frequency pump pulse. The dynamics of the photoexcited carrier density $N$, which is proportional to the perturbation of the baseline dielectric function $\Delta \varepsilon_r$, are extracted by monitoring the change in the reflected ($\Delta R$) and transmitted ($\Delta T$) broadband probe pulse intensity; (a) Microscopic schematic of a-Si:H showing the amorphous structure of the material and the effect of hydrogenation on lowering the dangling bond density.  (b) Conduction band density of states (DOS) schematic featuring the mobility edge at $\sim$1.76~eV (color boundary), which is the energy threshold between the extended and localized tail state mobility for photoexcited carriers. Photoexcited carriers $e^-$ dissipate their excess kinetic energy by scattering as optical phonon $\hbar\Omega_o$ emission during thermalization timescales.} 
    \label{fig:scheme}
\end{figure*}
The recent proliferation of amorphous, nanocrystalline, and polycrystalline semiconductors for photovoltaic (PV) and photoelectrochemical (PEC) devices \cite{DeWolf2012,Yoshikawa2017,Lin2013,Hu2014} has necessitated a deeper understanding of their microscopic electronic and structural properties. These materials differ significantly from crystalline systems as the presence of mid-gap states can modify their low-energy electronic and optical properties \cite{Cody1981,PhysRevB.5.594,Wong2021}. Disruption of the translational symmetry in disordered materials has been shown to greatly enhance electron--phonon coupling \cite{PhysRevB.82.134205}. The consequences of this vary significantly among different materials but can have a favorable effect on some key physical properties for optoelectronic devices. For example, owing to its low manufacturing cost and favorable optical properties, hydrogenated amorphous silicon (a-Si:H) is an archetypal amorphous semiconductor for thin-film optical energy conversion devices  \cite{Cody1981,Wong2021,4922525}. The disordered nature of a-Si:H serves as both a benefit, by increasing the absorption coefficient through relaxed momentum-conservation rules for interband transitions \cite{Cody1981,Oleary1}, and a drawback, by lowering carrier mobility \cite{Comber,PhysRevApplied.11.064039}. More recently, it has been shown that defect states in halide perovskites can be highly emissive \cite{Smith2018} and that polaron formation greatly increases diffusion lengths \cite{Stranks2013,Zhu2015,Miyata2017}. However, disorder in these materials makes them chemically unstable due to ion migration and dangling bonds, limiting their potential widespread use in devices \cite{Eames2015}.

These issues have driven the development of non-invasive, high-sensitivity characterization techniques to understand microscopic electronic and structural properties of device-relevant disordered systems. Transient optical spectroscopy is one widely used approach that measures time-dependent changes in the optical constants of a material \cite{Siedah_paper}. However, the stronger interactions between the electrons and nuclear degrees of freedom in disordered materials \cite{PhysRevB.82.134205,PhysRevB.95.104205} pose some challenges for extracting the essential optoelectronic properties from these methods. In the most extreme example of an amorphous semiconductor, the nature of the charge carrier becomes highly time-dependent as charges first localize in the tail (lower-mobility) and then defect states \cite{PhysRevLett.57.2438,Esser1,fauchet1992properties}. Faster non-radiative recombination driven by defects will also enhance both the picosecond (optical phonon) and nanosecond (acoustic phonon) thermal response of the system, leading to significant modifications of the local refractive index \cite{10.1063/1.368744,Scholz,Tanguy_asi}. Unlike crystalline materials, dynamic models must include these localization effects and the resulting phonon populations, i.e., it is not sufficient to consider only the rate of decay of the carrier density. In thin-film devices, with characteristic lengths less than one micrometer, interference effects can further complicate approaches to readily extract key electronic properties \cite{Leif}. As such, developing a holistic experimental methodology to model the key electronic properties of disordered semiconductor devices has been a challenge.

It is illustrative that despite being an excellent model system for amorphous semiconductors that has been studied for over five decades \cite{Chittick1969,Spear1975}, there is still no universal agreement on the fundamental carrier dynamics of a-Si:H. There have been numerous optical pump-probe studies to determine the transient optical response ($\Delta \varepsilon_r$) of a-Si:H \cite{Fauchet:89,PhysRevLett.57.2438,Liao2017-fo,Tanguy_asi}. These studies included the initial work by Esser et al. \cite{Esser1,Esser2,Esser3}, who reported that carriers recombine through localized defect states as well as a second-order bimolecular non-radiative recombination process at high injected carrier densities. Another study \cite{Scholz} contradicted Esser's claim of a second-order process and claimed that it was a third-order Auger process that captures the free carrier recombination dynamics. These discrepancies are important to resolve, as they directly affect the measurement of diffusion lengths for device quality characterization \cite{PRXEnergy.1.023008}. Additional reports have focused on specific aspects that affect the carrier recombination and diffusion dynamics \cite{10.1063/1.331545,111880}, e.g., the thermo-optical properties \cite{10.1063/1.343263}, defect probing \cite{PIA_frost,PIA_crandall,10.1063/1.363888}, or photonic effects. However, these aspects have not been integrated into a unified model or validated on a set of device-relevant thin-film structures.

\begin{figure*}
\centering
    \includegraphics[width=1\linewidth]{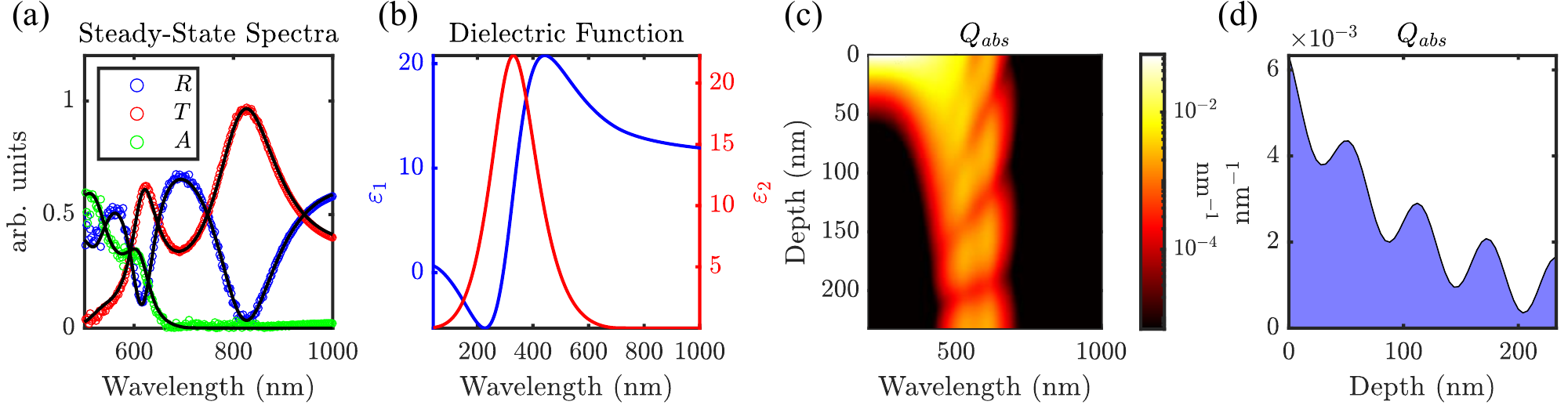}
    \caption{For the 233 nm a-Si:H film on a fused silica substrate: (a) Steady-state FT spectra (colored scatter), fitted with the TMM calculation (black lines); (b) Dielectric function of a-Si:H based on the CL model using parameters from \tabnref{tbl1}{}; (c) Optical power loss $Q_{abs}$ for the visible to near-infrared wavelength range; (d) Injected carrier profile from a $\lambda=520$ nm pump pulse at a fluence $\Phi$.}
    \label{fig:genprofile}
\end{figure*}

In this study, we present a holistic model for quantifying the essential optoelectronic properties of a-Si:H. Our approach allows us to discern electronic, thermal, and photonic contributions to the thin film's transient optical response. Using broadband pump-probe spectroscopic techniques (\figref{fig:scheme}{}), we isolate the transient absorption changes in a-Si:H films and quantify the essential contributions to $\Delta \varepsilon_r$ as a function of time. We extract relevant physical parameters from the transient optical response by linking the constituent spectral functions to an extended three-temperature model that captures the coupled electron-phonon dynamics. Hence, our approach is applicable to various thin films of different thickness and grown under different conditions. As this method explicitly includes spatial heterogeneities, it can be extended to more complicated systems such as nanoresonator arrays \cite{Shcherbakov2015} and multilayer heterostructures of a-Si:H and other amorphous semiconductors.

\section{Methods}\label{methods_section}
\subsection{a-Si:H Thin Film Sample Fabrication}
Thin films of a-Si:H were grown using plasma-enhanced chemical vapor deposition (PECVD) in an Oxford PlasmaPro 100 system. For a-Si:H deposition, we used a 210 sccm flow of a 10\% silane (SiH$_4$) and 90\% argon (Ar) gas mixture and an RF power of 10 W. The resulting effective deposition rate was $\sim0.5$ nm s$^{-1}$. To understand contributions from optical interference, we varied the film thickness. Our samples include 233 nm and 355 nm a-Si:H films on fused silica substrates, which exhibit distinct standing wave patterns.

\subsection{Optical Constant Determination}
The optical constants of the deposited a-Si:H films were determined using a J.A. Woollam Co. variable-angle spectroscopic ellipsometer (VASE), which measures the ratio of two reflected, orthogonally polarized beams that encapsulate both the amplitude $\tan (\Psi)$ and phase shift $\Delta$. The measurements were taken at incidence angles of 50$^{\circ}$ and 60$^{\circ}$ from the surface normal and in the wavelength range of 300--1300~nm. The experimental ellipsometric data were fit using a least-squares method within the WVASE32 ellipsometric software.

We determine the dielectric function ($\varepsilon_r=\varepsilon_1+i\varepsilon_2$) and the relevant electronic parameters of the system using the Cody--Lorentz (CL) model \cite{Ferlauto}, whose parameters include the bandgap energy $E_g$ and the width of the Urbach tail $E_u$. Within this framework, the system is described by three distinct functions: the Lorentz function ($L$, \eqnref{CL_mod}{a}) to describe the absorption into high-energy states, the Cody absorption for low-energy extended states ($G$, \eqnref{CL_mod}{b}) and the Urbach tail ($U$, \eqnref{CL_mod}{c}) for localized states below the band edge. The energy parameter $E_p$ is used to describe the transition between the Lorentz and Cody functions and the energy parameter $E_t=\hbar\omega_t$ is used to define the mobility edge between extended and localized states. Above the mobility edge, the imaginary part of the dielectric function $\varepsilon_2$ (\eqnref{CL_mod}{d}) is modeled using the product of the Lorentz and Cody functions, where $\Gamma$, $A_L$, and $E_0$ are the Lorentzian damping, amplitude and resonant energy parameters, respectively. Below the mobility edge, $\varepsilon_2$ is described by an exponentially decaying function with a characteristic width $E_u$. The real part $\varepsilon_1$ (\eqnref{CL_mod}{e}) was calculated using a numerical Kramers--Kronig (KK) transform \cite{ohta1988comparison, Lucarini_Peiponen_Saarinen_Vartiainen_2005b}. All fit parameters are summarized in \tabnref{tbl1}{}.

\begin{subequations}
\begin{equation}
 L(\omega,A_L,E_0,\Gamma)=\frac{A_LE_0\Gamma\ \hbar\omega}{\left((\hbar\omega)^2-E_0^2\right)^2+\Gamma^2(\hbar\omega)^2}
\end{equation}
\begin{equation}
    G(\omega,E_g,E_p)=\frac{(\hbar\omega-E_g)^2}{(\hbar\omega-E_g)^2+E_p^2}
\end{equation}
\begin{equation}
   U(\omega,E_t,E_u)=\frac{E_t  G(\omega_t)L(\omega_t)}{\hbar\omega} \exp\left[\frac{\hbar\omega-E_t}{E_u}\right]
\end{equation}
\begin{equation}
    \varepsilon_2(\omega) = \begin{cases} 
    G(\omega,E_g,E_p) L(\omega,A_L,E_0,\Gamma) & \hbar\omega > E_t \\[10pt]
    U(\omega,E_t,E_u) & \hbar\omega \le E_t
\end{cases}
\end{equation}
\begin{equation}
    \varepsilon_1(\omega) = \varepsilon_1(\infty) + \frac{2}{\pi} \mathcal{P} \int_{0}^{\infty} \frac{s\varepsilon_2}{s^2 - \omega^2} \, ds
\end{equation}
\label{CL_mod}
\end{subequations}

\begin{table}[ht!]
\caption{\label{tbl1}Cody--Lorentz model parameters}
\begin{ruledtabular}
\begin{tabular}{cccc}
 $\varepsilon_1(\infty)$ & $E_g$ (eV) & $E_t$ (eV) & $E_p$ (eV) \\
\colrule
 1 & 1.7185 & 1.7624 & 1.8225 \\[0.3cm]
 $E_u$ (eV) & $\Gamma$ (eV) & $A_L$ (eV) & $E_0$ (eV) \\
\colrule
 0.05 & 2.6167 & 110.63 & 3.605 \\
\end{tabular}
\end{ruledtabular}
\end{table}

The near-normal reflectance ($R$) and transmittance ($T$) spectra in the 500--1000 nm wavelength range were measured using a Bruker Invenio R Fourier-transform (FT) spectrometer equipped with a Si photodiode detector. Reflectance spectra are referenced to a silver mirror measured under the same conditions.  

\begin{figure*}
\centering
    \includegraphics[width=1\linewidth]{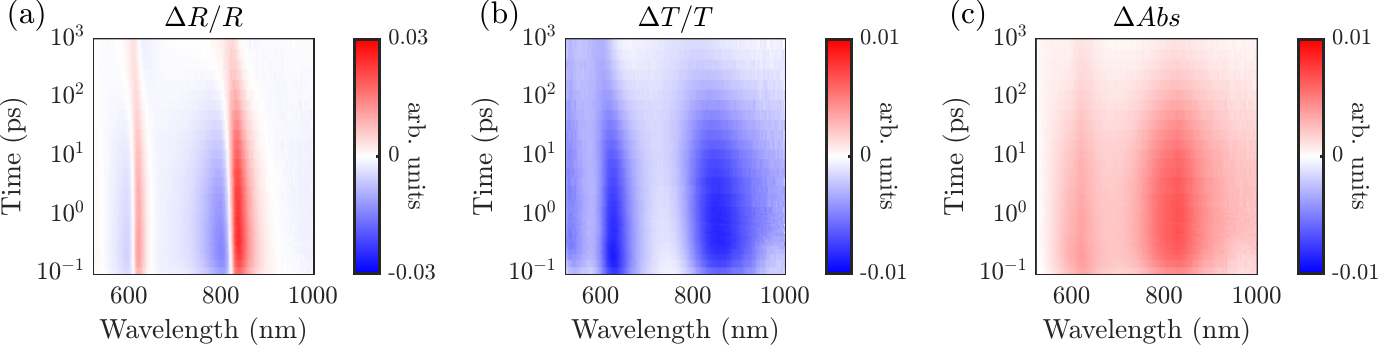}
    \caption{Experimental pump-probe data surface plots for the 233 nm a-Si:H film on a fused silica substrate, showing the transient changes in: (a) \(\Delta R/R\), (b) \(\Delta T/T\) and (c) \(\Delta Abs\) as a function of delay time and probe wavelength.}
    \label{fig:exp_data}
\end{figure*}

\subsection{Electromagnetic Modeling}
To determine the field profiles $E(z)$ within the thin films, we used the transfer matrix method (TMM) using standard approaches applied to the electric field distribution theory \cite{Leif}. We converted $E(z)$ into the source-normalized optical power loss density (\eqnref{Q_z}{}) using the divergence of the Poynting vector.
\begin{equation}
    Q_{abs}(\omega,z)=\frac{1}{2}\omega\varepsilon_0\varepsilon_2|E(\omega,z)|^2
    \label{Q_z}
\end{equation}
Here, $\varepsilon_0$ is the vacuum permittivity, $\omega$ is the angular frequency and $\varepsilon_2$ is the imaginary part of the dielectric function.
\subsection{Pump-Probe Spectroscopy}

Details of our high-sensitivity transient optical spectrometer have been previously described \cite{Siedah_paper}. Modulation of the pump beam in the ``on-on-off-off'' burst mode was accomplished using a pulse picker and external compressor. Data collection was performed using a high-speed CMOS sensor with a line rate of 90 kHz. Briefly, our samples were excited using pump pulses with a Gaussian temporal full width at half maximum (FWHM) of 100~fs and a center wavelength of $\lambda=520$ nm. The pump beam had a measured FWHM diameter of 767 $\mu \text{m}$ and was incident on our samples at an angle of 7$^{\circ}$, resulting in an elliptical spot with an area of $4.7\times10^{-3}\ \text{cm}^2$. The supercontinuum probe beam was generated using an yttrium aluminum garnet (YAG) crystal and spanned the spectral range from 500 to 1000 nm. The measured probe beam FWHM was 63 $\mu \text{m}$ with an angle of incidence of 15$^{\circ}$, resulting in an elliptical area of $3.2\times10^{-5}\ \text{cm}^2$. We varied the fluence of our pump beam between 12.5 and 50 $\mu \text{J} \cdot \text{cm}^{-2}$.

Transient optical data were collected in both reflection ($\Delta R/R$) and transmission ($\Delta T/T$) geometries. From these measurements, we can directly determine the transient absorption ($\Delta Abs$) signal (\eqnref{delta_abs}{}) and the corresponding changes in the complex optical constants. 
\begin{equation}
    \Delta Abs=-\log({1+\Delta R+\Delta T})
    \label{delta_abs}
\end{equation}
Here, \(\Delta R\) and \(\Delta T\) are the absolute changes in $R$ and $T$, calculated by multiplying the differential signals \(\Delta R/R\) and \(\Delta T/T\) by the measured linear $R$ and $T$ (see Appendix~\ref{app:abs}).

\section{Results and Discussion}
\subsection{Steady-State Optical Response}
We find that the linear optical response of our a-Si:H films is determined by both electronic and photonic effects. The transmission and reflection spectra are highly structured and exhibit a corresponding set of peaks and valleys whose spectral positions are a function of film thickness. For example, a 233 nm a-Si:H film shows a set of peaks (valleys) near 610 nm and 820 nm in the $T$ ($R$) spectrum (\figref{fig:genprofile}{a}). However, the absorptance of the sample, defined as $\mathcal{A}=1 - R-T$, is negligible for wavelengths longer than 620 nm. These spectra can be readily modeled following the determination of $\varepsilon_r$. To extract $\varepsilon_r$ of a-Si:H, we applied the CL model (\eqnref{CL_mod}{}) to the data obtained using spectroscopic ellipsometry (Methods), which includes an exponential distribution of localized tail states (Urbach tail) that extend below the mobility gap of a-Si:H \cite{Ferlauto}.

The validity of our $\varepsilon_r$ determination (\figref{fig:genprofile}{b}) was confirmed by comparing the steady-state $R$ and $T$ measurements to TMM calculations (\figref{fig:genprofile}{a}). In agreement with commonly reported values, a-Si:H exhibits a bandgap of $E_g=1.72$~eV and an Urbach tail of $E_u=0.05$~eV, which is a convolution of the band tails for both the valence- and conduction-band densities of states. We find that the mobility edge is located $0.04$~eV above $E_g$ (\figref{fig:scheme}{b}). The Lorentzian absorption, associated with the broadening of the energy bands due to the long-range disorder of a-Si:H, has a broad peak centered at $E_0=3.605$ eV. 

As suggested by the data, the structure in the steady-state $R$ and $T$ results from Fabry--P\'erot interference fringes that vary with film thickness. These interference modes have important consequences for the carrier dynamics in these films, since photoexcitation will generate a highly non-uniform charge distribution along the depth of the film. The width and depth of these modulations will depend on the excitation wavelength (\figref{fig:genprofile}{c}). At photon energies above the bandgap, the generation profiles reflect a convolution of the exponential decay of $E(z)$ due to strong absorption and the standing wave mode from interference (\figref{fig:genprofile}{d}). At photon energies below $E_g$, the standing wave condition dominates, with only weak absorption contributions from the localized Urbach tail states.

\subsection{Transient Optical Response}

We use transient optical spectroscopy to measure the carrier dynamics of a-Si:H in the thin film limit. The transient optical spectra result from a combination of electronic and photonic effects that arise from interactions with the pump and probe beams. Photoexcitation of the film by the pump pulse induces a highly non-uniform distribution of excess carrier density $N$, which induces a spatially varying perturbation $\Delta \varepsilon_r$ to the equilibrium $\varepsilon_r$. Similar to their linear counterparts (\figref{fig:genprofile}{a}), the transient reflectivity (\(\Delta R/R\), \figref{fig:exp_data}{a}) and transient transmission (\(\Delta T/T\), \figref{fig:exp_data}{b}) data are highly structured in the red and near-infrared (NIR) regions of the spectrum, with features that shift as a function of the film thickness. The \(\Delta R/R\) spectra exhibit dispersive-type lineshapes while the \(\Delta T/T\) spectra exhibit negative signals, indicating that the samples become more opaque after photoexcitation. In addition to modifications to the intrinsic light-matter interactions arising from $N$, changes to $\varepsilon_r$ will induce shifts of the Fabry--P\'erot interference modes. Thus, modulations seen in the recorded probe intensities are correlated with the steady-state Fabry--P\'erot modes from \figref{fig:genprofile}{} \cite{Fauchet:89,Esser2}. The positions of these features are relatively constant over the first 10 ps but then systematically blueshift on longer timescales. 

To facilitate the separation of the real and imaginary components of the optical constants, we isolate the transient absorption signal ($\Delta Abs$, \figref{fig:exp_data}{c}) from the film following the procedure described in Appendix~\ref{app:abs}. The $\Delta Abs$ signal is positive over the measured temporal window, indicating increased absorption in the excited state relative to the ground state. The $\Delta Abs$ spectrum is modulated at the spectral positions of the steady-state Fabry--P\'erot fringes, which supports the assignment that these peaks originate in part from photonic effects. Signals with a purely electronic origin would instead vary smoothly with wavelength, with an induced transparency (bleach) near the band edge due to state-blocking effects. 

We employ a transient optical response model for $\Delta\varepsilon_r$ that accounts for spatial inhomogeneities in the local dielectric properties. We model the carrier dynamics using a set of spatiotemporal functions to capture the recombination and diffusion of photoexcited charge carriers using an extended three-temperature model (eTTM, \secref{eTTM}{}). From these temporal dynamics, we reconstruct the full optical response using a set of spectral functions that are correlated to each of the energy subsystems from the eTTM (\secref{spectral_functions}{}).

\vspace*{0.5cm}
\subsection{Extended Three-Temperature Model}
\label{eTTM}

The presence of interference fringes in a-Si:H thin films enhances the sensitivity of the transient optical spectra to small changes in $\varepsilon_r$. As such, a proper description of this data set requires a model that describes both the electronic and thermal dynamics of our materials. To do this, we employ a system of four coupled equations that describe the time evolution of the excess carrier density ($N$, \eqnref{eq:rate_equations}{a}), the kinetic energy of these photogenerated charge carriers ($T_e$, \eqnref{eq:rate_equations}{b}), the effective optical phonon temperature ($T_p$, \eqnref{eq:rate_equations}{c}), and the acoustic phonon temperature ($T_l$, \eqnref{eq:rate_equations}{d}). The partitioning of the energy into these different subsystems allows us to characterize their distinct time dependence and effect on $\Delta\varepsilon_r$. Within this model, our source term $S$ (\eqnref{eq:rate_equations}{e}) is an optical pump pulse with fluence $\Phi$, photon energy $E_s$, and a Gaussian temporal width $\sigma=\tau_p/(2\sqrt{2\ln2})$, where $\tau_p=100$~fs is the pulse FWHM.

\begin{figure*}
    \centering
    \includegraphics[width=1\linewidth]{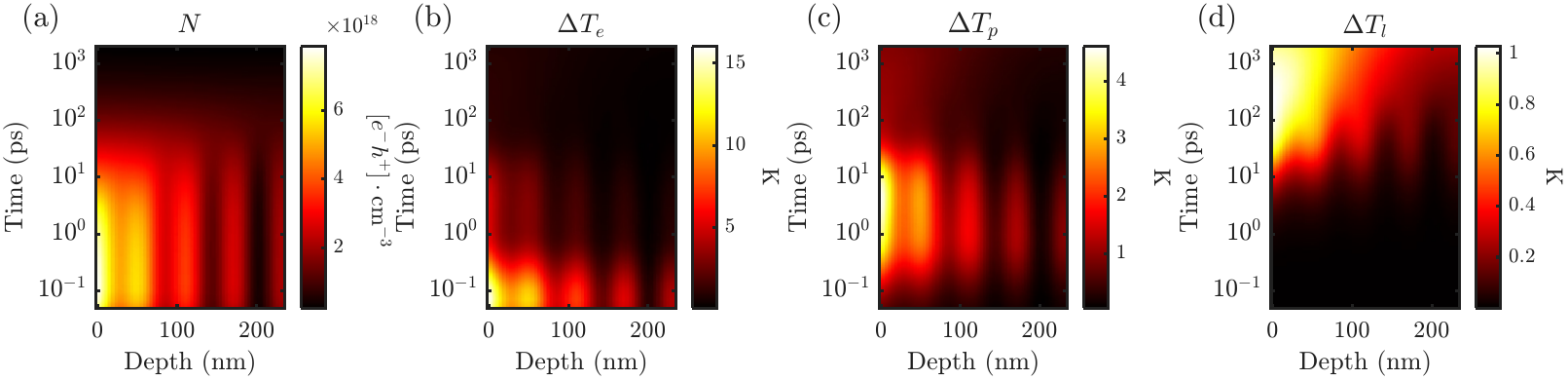}
    \caption{Extended three-temperature model results for a 233 nm a-Si:H film on a fused silica substrate, with a pump fluence $\Phi=50\ \mu\text{J} \cdot \text{cm}^{-2}$, as a function of depth and delay time $\Delta\tau$: (a) excess carrier density $N$; (b) electron temperature $T_e$; (c) optical phonon temperature $T_p$; (d) lattice (acoustic phonon) temperature $T_l$.}
    \label{fig:ttm}
\end{figure*}

\begin{widetext}
\begin{subequations}
\label{eq:rate_equations} 
\begin{gather}
\frac{\partial N}{\partial t}=\frac{\partial}{\partial z}\left(D\frac{\partial N}{\partial z}\right)-AN-BN^2-CN^3+\frac{S}{E_{s}}\\[0.4 cm]
C_e\frac{\partial T_e}{\partial t}=-G_{ep}(T_e-T_p)+E_gCN^3+S\frac{\Delta E}{E_s}\\[0.4 cm]
C_p\frac{\partial T_p}{\partial t}=G_{ep}(T_e-T_p)-G_{pl}(T_p-T_l)+E_g(AN+BN^2)\\[0.4 cm]
C_l\frac{\partial T_l}{\partial t}=k_l \frac{\partial^2 T_l}{\partial z^2} + G_{pl}(T_p-T_l)\\[0.4 cm]
S=\Phi Q_{abs}(z)\sqrt{\frac{1}{2\pi\sigma^2}}\exp{\left[-\frac{1}{2}\left(\frac{t}{\sigma}\right)^2\right]}  
\end{gather}
\end{subequations}
\end{widetext}

Charge carrier recombination occurs in the usual way, with a fluence-independent term associated with defect-assisted recombination (with a first-order rate constant $A$), in addition to bimolecular recombination of cooled electrons and holes (second-order rate constant $B$) and third-order Auger scattering ($C$). In \eqnref{eq:rate_equations}{}, we use previously reported parameters \cite{SupplementalMaterial,PhysRevLett.46.1223, 10.1063/1.368744, PhysRevB.95.104205,PhysRevB.89.125409, b1ry-rnqz, 10.1063/1.326326, 10.1063/1.111121, Queen2011, PhysRevLett.110.135901, PhysRevLett.96.055902, 10.1063/1.4803888, 10.1063/5.0304896, PhysRevLett.102.035901, Wada1996, PhysRevB.50.6077, PhysRevB.93.140201} except for the recombination coefficients $B$ and $C$. As the contributions of the higher-order terms scale with the carrier density, we determine $B$ and $C$ using a set of transient optical measurements over which the fluence is varied from 12.5 to 50 $\mu\text{J}\cdot\text{cm}^{-2}$. To characterize the spatial dynamics, we discretize the a-Si:H film into a mesh with sub-layers of 4~nm. We note that finer meshes did not result in any significant changes to the fit results. We restrict our diffusion model for carrier transport (\eqnref{eq:rate_equations}{a}) and thermal transport (\eqnref{eq:rate_equations}{d}) to one dimension (along the depth of the film) since the charge carrier density is uniform in the lateral direction within the probing region and carrier diffusion lengths are significantly smaller than the spot size of the probe \cite{10.1063/1.331545,111880,10.1063/1.363888}.

Using the eTTM, we calculate the time evolution of the individual energy subsystems (\figref{fig:ttm}{}). Briefly, these dynamics can be summarized in the following way. Photogenerated charge carriers are initially populated into delocalized states (above the mobility edge) following absorption of a pump pulse with photon energy $E_s=\hbar\omega_s$. We observe a spatially varying distribution of photoexcited carrier density $N$ with a depth-dependent ($z$) magnitude, proportional to $Q_{abs}$. These spatial fluctuations evolve over time, with the oscillations becoming less pronounced. Using the measured rate constants (\tabnref{tbl2}{}), we find that the effective charge carrier lifetime ($\tau^{-1}_{c}= A+BN+CN^2$) is approximately 10 ps near the surface for a fluence of 50 $\mu\text{J}\cdot\text{cm}^{-2}$ in a 233 nm film (\figref{fig:ttm}{a}). The first-order recombination coefficient, while negligible at the injected carrier densities presented here, was set to $1\times10^5\ \text{s}^{-1}$, corresponding to a trapped carrier lifetime of $10\ \mu \text{s}$. The uncertainties in $B$ and $C$ are estimated from the range of values that still reproduce the measured kinetics of both films.

Photon energy in excess of the bandgap ($\Delta E=E_s-E_g$) is converted into kinetic energy such that photogenerated charge carriers are described by an effective electron temperature ($T_e$). As such, the electron temperature also varies with depth within our film (\figref{fig:ttm}{b}). These hot carriers dissipate their excess kinetic energy through carrier-carrier and vibrational scattering and cool below the mobility edge \cite{PhysRevLett.46.1223,10.1063/1.368744}. As expected, our modeling indicates that this process primarily occurs within the first picosecond due to strong coupling with the phonon subsystem ($G_{ep}$). On longer timescales, the electrons are in thermal equilibrium with the optical phonons. The dynamics of charge-carrier cooling, as shown in \figref{fig:ttm}{b}, are directly linked to the decrease in carrier mobility (\figref{fig:scheme}{b}), which approaches the lower limits of a Drude-type model \cite{Esser2, PhysRevApplied.11.064039}. The value of the extended state mobility has been reported as $\mu_e > 5\ \text{cm}^2\ \text{V}^{-1}\text{s}^{-1}$, while the reported drift mobility of localized charge carriers is $\mu_d\sim$ 0.1--1~cm$^2$~V$^{-1}$s$^{-1}$ \cite{Comber,PhysRevApplied.11.064039,10.1063/1.98005}. Hence, we observe a time-dependent diffusion coefficient ($D$), directly linked to the carrier mobility.  

Both thermalization and population decay of photogenerated carriers result in the generation of excess optical phonons (OP), with an effective temperature $T_p$. In disordered semiconductors like a-Si:H, both first- and second-order recombination generate optical phonons since bimolecular recombination primarily occurs as a non-radiative process from localized states below the mobility edge \cite{fauchet1992properties,Fauchet:89}. Anharmonic decay of OPs into acoustic phonons ($G_{pl}$) subsequently raises the temperature of the lattice ($T_l$). We find that the optical phonon dynamics evolve on 1--10 ps timescales (\figref{fig:ttm}{c}), and that lattice heating effects dominate on timescales longer than $100$ ps (\figref{fig:ttm}{d}). The diffusivity of the energy stored in $T_p$ is negligible, due to the high degree of localization. Thermal conduction of excess acoustic phonons is also relevant on the timescales associated with our experiment. 

\begin{table}[h!]
\caption{\label{tbl2}Recombination coefficients}
\begin{ruledtabular}
\begin{tabular}{ccc} 
\textrm{$A$ ($\text{s}^{-1}$)}&
\textrm{$B$ ($\text{cm}^3\text{s}^{-1}$)}&
\textrm{$C$ ($\text{cm}^6\text{s}^{-1}$)}\\
\colrule
$1\times10^5$ & $(1.3\pm0.5)\times10^{-9}$ & $(1.5\pm0.5)\times10^{-27}$\\
\end{tabular}
\end{ruledtabular}
\end{table}

\begin{figure*}
    \centering
   \includegraphics[width=1\linewidth]{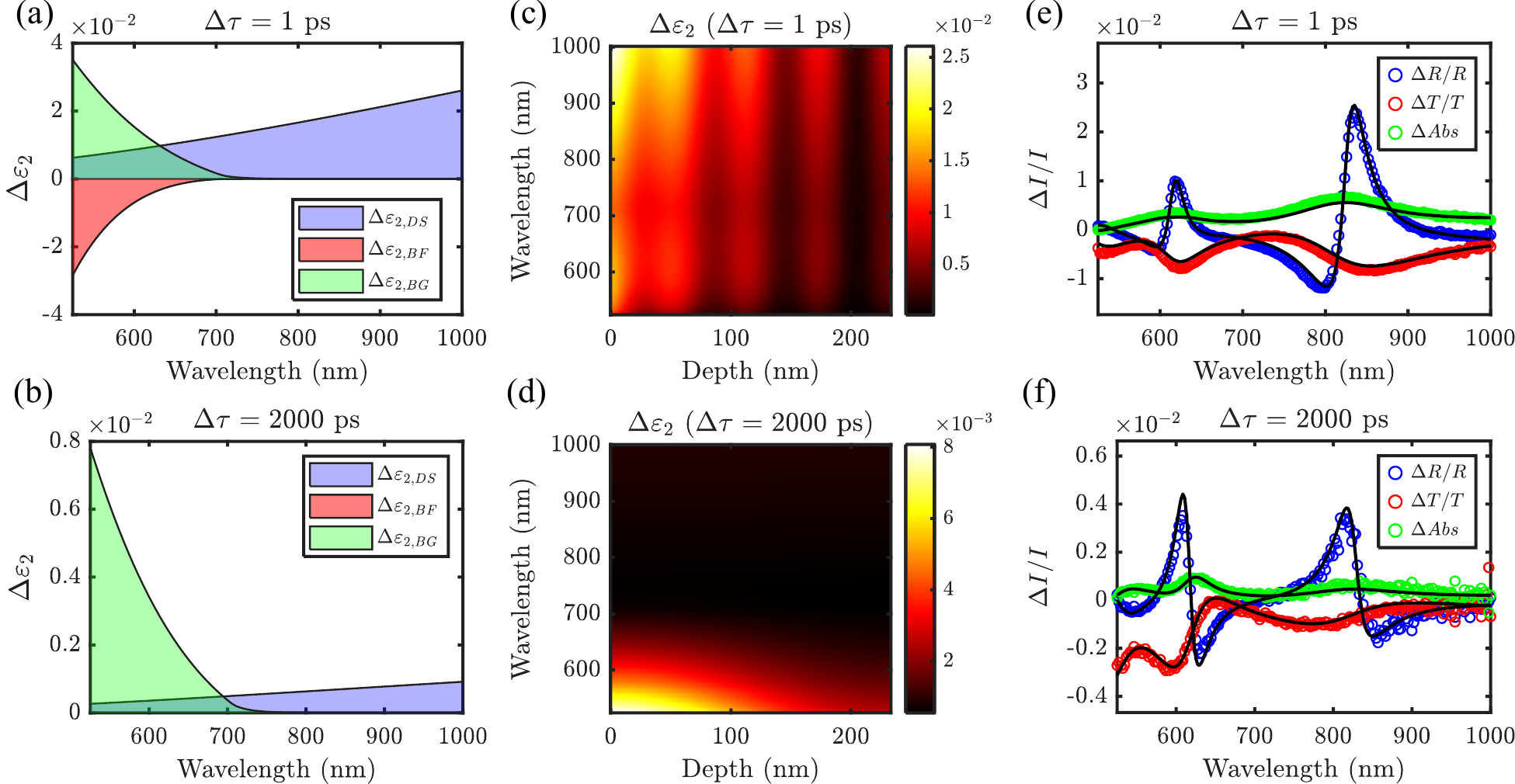}
    \caption{For the 233 nm a-Si:H film on a fused silica substrate: Spectral function contributions to $\Delta\varepsilon_{2}$ at delay times (a) $\Delta\tau=1$ ps and (b) $\Delta\tau=2000$ ps. Surface plots of $\Delta\varepsilon_{2}$ as a function of depth within the film and probing wavelength range show the total $\Delta\varepsilon_{2}$ at (c) $\Delta\tau=1$ ps and (d) $\Delta\tau=2000$ ps delay times. The TMM-based model output (black) compared to the respective experimental data as colored scatter plots of $\Delta R/R$ (blue), $\Delta T/T$ (red) and $\Delta Abs$ (green) is shown at delay times of (e) $\Delta\tau=1$ ps and (f) $\Delta\tau=2000$ ps.}
    \label{fig:fig5}
\end{figure*}

\subsection{Spectral Functions}
\label{spectral_functions}

The frequency-dependent $\Delta\varepsilon_r$ can be reconstructed, largely from first principles, following the partitioning of energy into subsystems with a well-defined temporal evolution. For example, for an arbitrary time $t$ (i.e., $\Delta\tau$) following photoexcitation, we can calculate the total $\Delta\varepsilon_r$ from its distinct contributions that encapsulate the free carrier response ($\Delta\varepsilon_{DS}$), electronic state-blocking effects ($\Delta\varepsilon_{BF}$), and shifts of the electronic parameters due to thermal effects ($\Delta\varepsilon_{BG}$):
\begin{multline}
\Delta\varepsilon_r(t)=\Delta\varepsilon_{DS}(N,\Delta T_{e})+ \\
\Delta\varepsilon_{BF}(N,\Delta T_{e}) + \Delta\varepsilon_{BG}(\Delta T_{p})
\label{deps_tot}
\end{multline}
Here, $N$, $\Delta T_{e}$, and $\Delta T_{p}$, and their time evolution, are determined from the coupled equations introduced in \secref{eTTM}{}. 

Our free-carrier spectral contribution is characterized using a Drude--Smith (DS) model (\eqnref{drude}{}) that accounts for partial localization of free carriers via the Smith parameter $C_S\in[-1,0]$ \cite{Drude_smith}. 
\begin{equation}
\Delta\varepsilon_{DS}=-\frac{Ne^2}{\varepsilon_0m^*}\frac{1}{\omega^2+i\omega\gamma_{D}}\left(1+\frac{C_{S}}{1-i\omega\tau_D}\right)
\label{drude}
\end{equation}
Here, $m^*=0.12m_0$ is the effective mass, $\varepsilon_0$ is the vacuum permittivity and $e$ is the elementary charge. For carriers with excess kinetic energy that are populated at delay times $\Delta\tau\le1$ ps (\figref{fig:fig5}{a}, blue), the optical response is approximately Drude-like ($C_S=0$), and the magnitude of the change in the dielectric function is directly proportional to the excess carrier density ($N$). The average scattering time $\tau_{D}=\gamma_{D}^{-1}$ has been reported to have minimal variation within the extended states, commonly cited as $\tau_{D}\sim 0.5\ \text{fs}$ \cite{Fauchet:89,Esser2,Esser3, fauchet1992properties, Tanguy_asi}. However, as the excess kinetic energy of photoexcited carriers $T_e$ decreases, carriers relax toward the mobility edge and experience greater localization ($C_S<0$) \cite{Esser2, PhysRevApplied.11.064039}. We find that after a delay time of approximately 5~ps the data can be fit with a constant Smith parameter $(C_S \sim -0.4)$, consistent with carrier relaxation into the tail states (\figref{fig:scheme}{b}). This model was also benchmarked against a diffusive transport Drude-type model and yielded equivalent results \cite{SupplementalMaterial}.

\begin{figure*}
    \centering
   \includegraphics[width=1\linewidth]{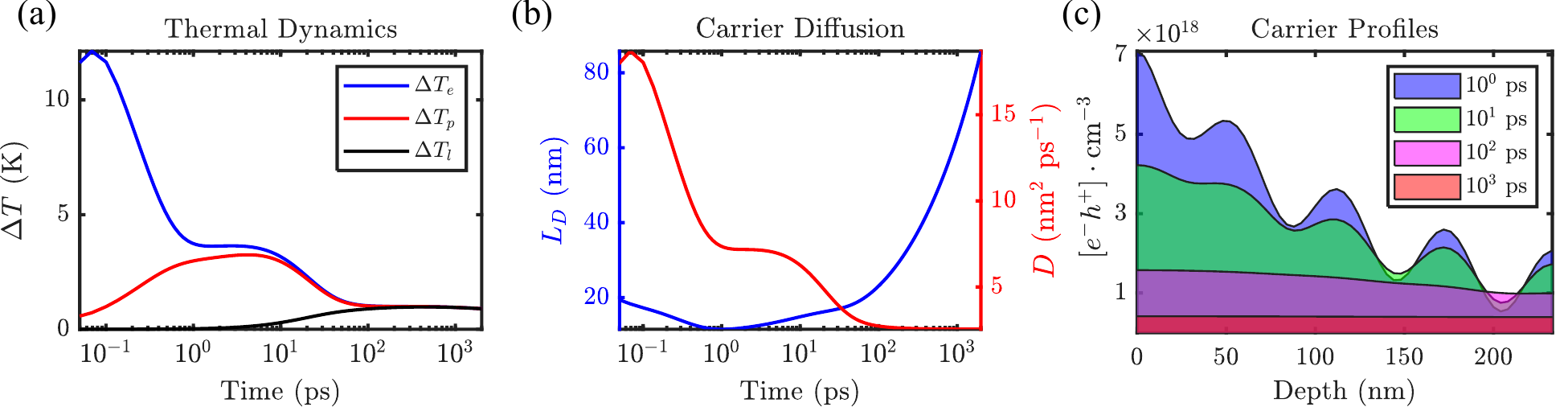}
    \caption{(a) Energy exchange between the three thermal subsystems involving hot carriers ($T_e$), optical phonons ($T_p$) and lattice/acoustic phonons ($T_l$); (b) Evolution of the diffusion length and diffusion coefficient as a function of delay time; (c) Photoexcited carrier density profile at selected delay times.}
    \label{fig:profile}
\end{figure*}

An additional electronic contribution to $\Delta\varepsilon_r$ proportional to $N$ arises from band-filling effects $\Delta\varepsilon_{BF}$ stemming from the Pauli exclusion principle \cite{Fauchet:89}. In semiconductors, this effect can be described with the following equation \cite{Pierce} and yields a net negative absorption contribution near the band edge (\figref{fig:fig5}{a}, red):
\begin{equation}
\Delta\varepsilon_{2,BF}=-C_{BF}\Delta T^{\text{norm}}N\frac{\varepsilon_2}{\exp{\left[\frac{\hbar\omega-E_F}{k_BT}\right]}+1}
\label{BF}
\end{equation}

Here, $C_{BF}$ is a proportionality constant that we determined from fitting the films at their respective fluences \cite{SupplementalMaterial}. In general, a calculation of $\Delta\varepsilon_{2,BF}$ is computationally demanding, since $E_F$ evolves with $T_e$, which requires successive numerical KK integral evaluations. As an approximation, we evaluate the Fermi factor at a constant temperature and scale $\Delta\varepsilon_{BF}$ by a normalized temperature decay function $\Delta T^{\text{norm}}$ (see Supplemental Material \cite{SupplementalMaterial}). Thus, $\Delta\varepsilon_{BF}$ decays to zero as the carriers thermalize, resulting in a faster overall decay compared to $\Delta\varepsilon_{DS}$. As such, this term can be ignored on timescales longer than a few tens of ps (\figref{fig:fig5}{a}). We verified that this approximation had minimal effect on the accuracy of our model. 
 
To account for interactions with optical and acoustic phonons, we introduce an approximation in which the broadening and redshift of the energy bands are captured through a modification of the CL model parameters \cite{Cody1981,10.1063/1.343263,Tanguy_asi}. This contributes a net positive absorption near the band edge in our model for $\Delta\varepsilon_{2}$ (\figref{fig:fig5}{a,b}, green). We defined the functional form of $\Delta\varepsilon_{BG}$ such that $E_g$ and $E_0$ are shifted by $\Delta E_{BG}\propto \Delta T_p$, as shown in \eqnref{temp}{}:
\begin{equation}
    \Delta\varepsilon_{BG}=\varepsilon_r(E_g-\Delta E_{BG},E_0-\Delta E_{BG})-\varepsilon_r(E_g,E_0)
    \label{temp}
\end{equation}
This linear approximation of $\Delta E_{BG}$ with $\Delta T_p$ is reasonable since the magnitude of $\Delta\varepsilon_{BG}$ is less than one percent of $\varepsilon_2$. The defined shift in the CL parameters is also consistent with the Thomas--Reiche--Kuhn (TRK) sum rules, as a rigid shift in the joint density of states \cite{tompkins2005handbook}. We determine the bandgap temperature coefficient $dE_g/dT=-(8\pm1)\times10^{-4}\ \text{eV}\ \text{K}^{-1}$ by adjusting the magnitude of $\Delta E_{BG}$ such that the contributions from $\Delta\varepsilon_{BG}$ are appropriate to reproduce the transient optical spectra at late times for several values of $T_p$. Our result is consistent with previous findings on the temperature dependence of the optical absorption edge of a-Si \cite{10.1063/1.343263}.

\subsection{Optoelectronic Properties}

By combining the temporal and spectral models, we quantify the spatial energy distribution and infer the transport properties of photoexcited carriers. For example, at $t=1$~ps, large values of $N$ and $T_e$ result in significant electronic contributions to $\Delta\varepsilon_{2}$, which are characterized by Drude--Smith components rising toward longer wavelengths and a strong negative component decreasing toward the blue, which results from band-filling effects (\figref{fig:fig5}{a}). The dielectric function is highly non-uniform along the depth of the film (\figref{fig:fig5}{c}) and retains memory of the instantaneous carrier generation profile. For long delay times (e.g., 2000 ps), band-filling effects are negligible and contributions from carriers localized below the mobility edge are small (\figref{fig:fig5}{b}). In contrast to early times, thermal effects are large and $\Delta\varepsilon_{2}$ increases with decreasing wavelength. Due to the low diffusivity of charge carriers and the low thermal conductivity of the lattice, the thermal contributions that shift the band edge are concentrated close to the surface (\figref{fig:fig5}{d}) where absorption is highest. Importantly, our functional form for $\Delta\varepsilon_{r}$ reproduces the experimentally measured $\Delta R/R$, $\Delta T/T$, and $\Delta Abs$ as the dominant terms evolve from early (\figref{fig:fig5}{e}) to late times (\figref{fig:fig5}{f}) without additional adjustment. 

The calculated $\varepsilon_{r}(z,\lambda,t)$ is able to simultaneously reproduce the distinct functional forms of $\Delta R/R$, $\Delta T/T$, and $\Delta Abs$ for all measured wavelengths and times \cite{SupplementalMaterial}. Our results demonstrate that interpreting single-wavelength decay kinetics to infer carrier dynamics without explicit consideration of a temporally evolving effective carrier mobility and temperature-dependent changes near the absorption edge can lead to erroneous conclusions. For example, reported decay rates vary widely in the literature, with differing conclusions about the dominant recombination mechanism \cite{Esser1,Fauchet:89, Scholz}. In our model, evolving the Smith parameter ($C_S$) to account for the effect of carrier localization captures the essential physics of cooling and avoids overestimation of decay rates. As the carrier response diverges from the idealized Drude model, the dispersion of $\Delta\varepsilon_{DS}$ decreases since $T_e$ decays faster than $N$. As such, a broadband spectral fitting procedure is needed to distinguish between the flattening of the dispersion curvature and carrier recombination, which both modulate $\Delta\varepsilon_{DS}$.

As a result of both recombination and increased localization, monochromatic probes of transient optical data will exhibit a faster effective ``amplitude'' decay, especially when measured over a limited range of delay times. In our measurements, for a spatially averaged photoexcited carrier density $\langle N_0 \rangle\sim8.6 \times 10^{17}\ \text{cm}^{-3}$ (for the 355 nm film at $\Phi=21\ \mu\text{J}\cdot\text{cm}^{-2}$) \cite{SupplementalMaterial}, second-order free carrier recombination with $B =(1.3\pm0.5)\times 10^{-9}\ \text{cm}^3\text{s}^{-1}$ contributes comparably to third-order Auger recombination, and it dominates the decay kinetics once the carrier density falls below $N^*=B/C\approx9\times10^{17}\ \text{cm}^{-3}$. Third-order Auger recombination dominates at early times for high fluences, e.g., $\langle N_0 \rangle\sim3.3 \times 10^{18}\ \text{cm}^{-3}$ (for the 233~nm film at $\Phi=50\ \mu\text{J}\cdot\text{cm}^{-2}$).

Our value of $B$ is lower than the reported value by Esser et al. of $(6\pm0.5)\times 10^{-9}\ \text{cm}^3\text{s}^{-1}$ \cite{Esser1,Esser2,Esser3}, whose fit was constrained to early delay times of less than $\sim20$ ps. More recent work from Scholz et al. \cite{Scholz} extended the data set to a longer delay range of up to $\sim100$ ps. Since purely second-order decay was not sufficient to fit single-wavelength kinetics at longer delay times, Scholz et al. concluded that third-order recombination was the dominant mechanism, with a rate constant of $(2.3\pm0.6)\times 10^{-29}\ \text{cm}^6\text{s}^{-1}$ at carrier densities of $10^{19}$--$10^{20}\ \text{cm}^{-3}$, approximately 65 times lower than ours. Our model retains both the second- and third-order terms and shows that, in the density range studied here, the dominant recombination order depends on the injected carrier density.

By capturing the time dependence of key parameters (e.g., $T_e, D, \tau_{c}$) we can construct a complete picture of the charge and thermal transport dynamics in a-Si:H. We define the carrier diffusion coefficient $D(t)$ using the Einstein relation \cite{SupplementalMaterial}, noting that it evolves with time since the mobility varies with the electronic temperature $T_e$. This variation in $T_e$ with time is especially pronounced near the surface of the film (\figref{fig:profile}{a}), where most of the optical energy is absorbed. Importantly, the electronic temperature remains elevated over a timescale of 100 ps due to the relatively slow rate of decay of the optical phonon population \cite{Lin2024}. The subsequent optical phonon decay decreases the carrier mobility from the upper-bound extended state mobility of $\mu_e$ to the lower-end band tail drift mobility $\mu_d$. In addition, the effective carrier lifetime ($\tau_{c}$) depends on $N$, which also varies with time and depth. As a result, the calculated carrier-density-dependent diffusion length $L_D=\sqrt{D\tau_{c}}$ \cite{111880, PRXEnergy.1.023008} exhibits a rapid initial decay due to carrier cooling over the first picosecond, then increases in time as the carrier density and the effective recombination rate decrease (\figref{fig:profile}{b}).

Our data analysis indicates that the photoexcited carrier profile homogenizes over tens of picoseconds due to both local carrier recombination and diffusion. Near the surface, where the initial carrier density is a maximum, $N$ decays rapidly from its initial value (\figref{fig:profile}{c}) due to higher-order recombination terms. For example, after a delay time of 100 ps, the carrier density near the surface has decayed by a factor of $\sim4$, even though the spatially integrated carrier density decays by a smaller factor of 2.4. In contrast, changes in the carrier density near the opposite side of the film are driven by diffusion. At a depth of 200 nm, the initial carrier density is more than an order of magnitude lower than near the surface, resulting in a much longer effective $\tau_{c}$. As a consequence, we observe that the local carrier density in this region instead exhibits a net rise after 100 ps. We note that thermal equilibration (\figref{fig:profile}{a}) occurs at a slower rate than homogenization of the carrier profile.

\section{Conclusions}
We have shown that broadband pump-probe spectroscopy techniques can be a powerful way to monitor carrier population dynamics and quantify the transient dielectric function changes of a-Si:H thin films. We have demonstrated that, using an eTTM and a set of spectral functions corresponding to the electronic and thermal effects, we are able to separate the electronic, thermal, and photonic contributions to the transient optical response. At carrier densities of $\sim10^{18}\ \text{cm}^{-3}$, we extract recombination coefficients of $B=(1.3\pm0.5)\times10^{-9}\ \text{cm}^3\text{s}^{-1}$ and $C=(1.5\pm0.5)\times10^{-27}\ \text{cm}^6\text{s}^{-1}$, a bandgap temperature coefficient of $dE_g/dT=-(8\pm1)\times10^{-4}\ \text{eV}\ \text{K}^{-1}$, and a Smith parameter of $C_S\sim-0.4$ after $\sim5$ ps, consistent with carrier localization in the tail states. Both higher-order recombination and carrier diffusion homogenize the initially non-uniform carrier density within $\sim100$ ps. Because these parameters depend on the deposition conditions and quality of a-Si:H, our model provides a framework to extract them for each set of films, including the non-trivial thermal contributions to the refractive index. This allows us to quantify essential optoelectronic properties of amorphous semiconductors relevant to thin-film PV and PEC devices. Furthermore, this methodology can be extended to treat more complex photonic systems such as nanoresonators and multilayer heterostructures.

\begin{acknowledgments}
This work was supported by the donors of the ACS Petroleum Research Fund under Grant No. 65743 ND6. The authors acknowledge access to the facilities and research infrastructure of the Phase II NSF CREST Center IDEALS (Grant No. NSF-HRD-2112550).
\end{acknowledgments}

 \section{Data availability}
The data that support the findings of this study are available
from the corresponding author upon reasonable request.

\appendix
\section{Transient absorption calculation}
\label{app:abs}
To calculate the transient change in absorptance from the experimental data, we use $\Delta R/R$, $\Delta T/T$, and the steady-state reflectance ($R$) and transmittance ($T$).
\begin{equation*}
\frac{\Delta I}{I}=\frac{I_{on}-I_{off}}{I_{off}}
\end{equation*}
Let $R_{off}=R$ and $T_{off}=T$:
\begin{align*}
    \begin{matrix}
    \Delta R_\% = \displaystyle\frac{\Delta R}{R} \\[0.2cm]
    \Delta R=R_{off}\cdot\Delta R_\% \\[0.2cm]
     R_{on}=R_{off}+\Delta R
\end{matrix} &&
    \begin{matrix}
   \Delta T_\%=\displaystyle\frac{\Delta T}{T}\\[0.2cm]
  \Delta T=T_{off}\cdot\Delta T_\%\\[0.2cm]
     T_{on}=T_{off}+\Delta T
\end{matrix}
\end{align*}
To calculate the transient change in absorptance from the calculated result:
\begin{align*}
 \begin{matrix}
    \Delta \mathcal{A}=\mathcal{A}_{on}-\mathcal{A}_{off}\\[0.2cm]
    \mathcal{A}_{on}=1-R_{on}-T_{on}\qquad  \mathcal{A}_{off}=1-R_{off}-T_{off}
\end{matrix}
\end{align*}
To get an expression for $\Delta \mathcal{A}$ in terms of $\Delta R$ and $\Delta T$: 
\begin{align*}
\begin{matrix}
 \Delta \mathcal{A} =1-R_{on}-T_{on} - \left(1-R_{off}-T_{off}\right)\\[0.2cm]
\Delta \mathcal{A}=-\Delta R-\Delta T
\end{matrix}
\end{align*}
To get transient absorption: 
\begin{gather*}
\begin{matrix}
\Delta Abs=-\log\left( 1-\Delta \mathcal{A}\right)\\[0.2cm]
\Delta Abs=-\log\left( 1+\Delta R+\Delta T\right)
\end{matrix}
\end{gather*}

\bibliography{apssamp}

@article{PhysRevB.95.104205,
  title = {First-principles simulations of vibrational decay and lifetimes in $a$-Si:H and $a$-Si:D},
  author = {Atta-Fynn, Raymond and Drabold, David A. and Elliott, Stephen R. and Biswas, Parthapratim},
  journal = {Phys. Rev. B},
  volume = {95},
  issue = {10},
  pages = {104205},
  numpages = {9},
  year = {2017},
  month = {Mar},
  publisher = {American Physical Society},
  doi = {10.1103/PhysRevB.95.104205},
  url = {https://link.aps.org/doi/10.1103/PhysRevB.95.104205}
}

@article{PhysRevB.89.125409,
  title = {Phonon decay in silicon nanocrystals: Fast phonon recycling},
  author = {Prokofiev, A. A. and Poddubny, A. N. and Yassievich, I. N.},
  journal = {Phys. Rev. B},
  volume = {89},
  issue = {12},
  pages = {125409},
  numpages = {5},
  year = {2014},
  month = {Mar},
  publisher = {American Physical Society},
  doi = {10.1103/PhysRevB.89.125409},
  url = {https://link.aps.org/doi/10.1103/PhysRevB.89.125409}
}

@article{10.1063/5.0304896,
    author = {Zaccone, Alessio},
    title = {Phonon-confinement theory of thermal conductivity in ultrathin silicon films},
    journal = {Journal of Applied Physics},
    volume = {138},
    number = {22},
    pages = {225305},
    year = {2025},
    month = {12},
    issn = {0021-8979},
    doi = {10.1063/5.0304896},
    url = {https://doi.org/10.1063/5.0304896}
}

@article{b1ry-rnqz,
  title = {Electron-phonon coupling in polycrystalline silicon},
  author = {Liu, Wenxiang and Xiang, Xing and Zhou, Yanguang},
  journal = {Phys. Rev. B},
  volume = {112},
  issue = {15},
  pages = {155301},
  numpages = {10},
  year = {2025},
  month = {Oct},
  publisher = {American Physical Society},
  doi = {10.1103/b1ry-rnqz},
  url = {https://link.aps.org/doi/10.1103/b1ry-rnqz}
}

@article{PhysRevB.82.134205,
  title = {Phonon-coupling enhanced absorption of alloyed amorphous silicon for solar photovoltaics},
  author = {Kim, Jedo and Kaviany, Massoud},
  journal = {Phys. Rev. B},
  volume = {82},
  issue = {13},
  pages = {134205},
  numpages = {6},
  year = {2010},
  month = {Oct},
  publisher = {American Physical Society},
  doi = {10.1103/PhysRevB.82.134205},
  url = {https://link.aps.org/doi/10.1103/PhysRevB.82.134205}
}

@article{PhysRevB.93.140201,
  title = {Size effects on the thermal conductivity of amorphous silicon thin films},
  author = {Braun, Jeffrey L. and Baker, Christopher H. and Giri, Ashutosh and Elahi, Mirza and Artyushkova, Kateryna and Beechem, Thomas E. and Norris, Pamela M. and Leseman, Zayd C. and Gaskins, John T. and Hopkins, Patrick E.},
  journal = {Phys. Rev. B},
  volume = {93},
  issue = {14},
  pages = {140201(R)},
  numpages = {5},
  year = {2016},
  month = {Apr},
  publisher = {American Physical Society},
  doi = {10.1103/PhysRevB.93.140201},
  url = {https://link.aps.org/doi/10.1103/PhysRevB.93.140201}
}

@article{PhysRevB.50.6077,
  title = {Thermal conductivity of a-Si:H thin films},
  author = {Cahill, David G. and Katiyar, M. and Abelson, J. R.},
  journal = {Phys. Rev. B},
  volume = {50},
  issue = {9},
  pages = {6077--6081},
  numpages = {0},
  year = {1994},
  month = {Sep},
  publisher = {American Physical Society},
  doi = {10.1103/PhysRevB.50.6077},
  url = {https://link.aps.org/doi/10.1103/PhysRevB.50.6077}
}

@article{Wada1996,
  title = {Thermal Conductivity of Amorphous Silicon},
  author = {Wada, Hiroshi and Kamijoh, Takeshi},
  journal = {Japanese Journal of Applied Physics},
  volume = {35},
  number = {5B},
  pages = {L648--L650},
  year = {1996},
  publisher = {The Japan Society of Applied Physics},
  doi = {10.1143/JJAP.35.L648}
}

@article{PhysRevLett.102.035901,
  title = {High Thermal Conductivity of a Hydrogenated Amorphous Silicon Film},
  author = {Liu, Xiao and Feldman, J. L. and Cahill, D. G. and Crandall, R. S. and Bernstein, N. and Photiadis, D. M. and Mehl, M. J. and Papaconstantopoulos, D. A.},
  journal = {Phys. Rev. Lett.},
  volume = {102},
  issue = {3},
  pages = {035901},
  numpages = {4},
  year = {2009},
  month = {Jan},
  publisher = {American Physical Society},
  doi = {10.1103/PhysRevLett.102.035901},
  url = {https://link.aps.org/doi/10.1103/PhysRevLett.102.035901}
}

@article{10.1063/1.326326,
    author = {Fritzsche, H. and Tanielian, M. and Tsai, C. C. and Gaczi, P. J.},
    title = {Hydrogen content and density of plasma-deposited amorphous silicon-hydrogen},
    journal = {Journal of Applied Physics},
    volume = {50},
    number = {5},
    pages = {3366-3369},
    year = {1979},
    month = {05},
    issn = {0021-8979},
    doi = {10.1063/1.326326},
    url = {https://doi.org/10.1063/1.326326}
}

@article{10.1063/1.111121,
    author = {Custer, J. S. and Thompson, Michael O. and Jacobson, D. C. and Poate, J. M. and Roorda, S. and Sinke, W. C. and Spaepen, F.},
    title = {Density of amorphous Si},
    journal = {Applied Physics Letters},
    volume = {64},
    number = {4},
    pages = {437-439},
    year = {1994},
    month = {01},
    issn = {0003-6951},
    doi = {10.1063/1.111121},
    url = {https://doi.org/10.1063/1.111121}
}

@phdthesis{Queen2011,
  author       = {Queen, Daniel Robert},
  title        = {The specific heat of pure and hydrogenated amorphous silicon},
  school       = {University of California, Berkeley},
  year         = {2011},
  address      = {Berkeley, CA},
  url          = {https://escholarship.org/uc/item/58d766kb},
}

@article{PhysRevLett.110.135901,
  title = {Excess Specific Heat in Evaporated Amorphous Silicon},
  author = {Queen, D. R. and Liu, X. and Karel, J. and Metcalf, T. H. and Hellman, F.},
  journal = {Phys. Rev. Lett.},
  volume = {110},
  issue = {13},
  pages = {135901},
  numpages = {5},
  year = {2013},
  month = {Mar},
  publisher = {American Physical Society},
  doi = {10.1103/PhysRevLett.110.135901},
  url = {https://link.aps.org/doi/10.1103/PhysRevLett.110.135901}
}

@article{PhysRevLett.96.055902,
  title = {Thermal Conductivity and Specific Heat of Thin-Film Amorphous Silicon},
  author = {Zink, B. L. and Pietri, R. and Hellman, F.},
  journal = {Phys. Rev. Lett.},
  volume = {96},
  issue = {5},
  pages = {055902},
  numpages = {4},
  year = {2006},
  month = {Feb},
  publisher = {American Physical Society},
  doi = {10.1103/PhysRevLett.96.055902},
  url = {https://link.aps.org/doi/10.1103/PhysRevLett.96.055902}
}

@article{10.1063/1.4803888,
    author = {Roura, P. and Ta{\"\i}r, F. and Farjas, J. and Roca i Cabarrocas, P.},
    title = {Measurement of the specific heat and determination of the thermodynamic functions of relaxed amorphous silicon},
    journal = {Journal of Applied Physics},
    volume = {113},
    number = {17},
    pages = {173515},
    year = {2013},
    month = {05},
    issn = {0021-8979},
    doi = {10.1063/1.4803888},
    url = {https://doi.org/10.1063/1.4803888},
}

@article{10.1063/1.368744,
    author = {White, J. O. and Cuzeau, S. and Hulin, D. and Vanderhaghen, R.},
    title = {Subpicosecond hot carrier cooling in amorphous silicon},
    journal = {Journal of Applied Physics},
    volume = {84},
    number = {9},
    pages = {4984-4991},
    year = {1998},
    month = {11},
    issn = {0021-8979},
    doi = {10.1063/1.368744},
    url = {https://doi.org/10.1063/1.368744},
}

@article{PhysRevLett.46.1223,
  title = {Hot-Carrier Thermalization in Amorphous Silicon},
  author = {Vardeny, Z. and Tauc, J.},
  journal = {Phys. Rev. Lett.},
  volume = {46},
  issue = {18},
  pages = {1223--1226},
  numpages = {0},
  year = {1981},
  month = {May},
  publisher = {American Physical Society},
  doi = {10.1103/PhysRevLett.46.1223},
  url = {https://link.aps.org/doi/10.1103/PhysRevLett.46.1223}
}

@article{Ferlauto,
    author = {Ferlauto, A. S. and Ferreira, G. M. and Pearce, J. M. and Wronski, C. R. and Collins, R. W. and Deng, Xunming and Ganguly, Gautam},
    title = {Analytical model for the optical functions of amorphous semiconductors from the near-infrared to ultraviolet: Applications in thin film photovoltaics},
    journal = {Journal of Applied Physics},
    volume = {92},
    number = {5},
    pages = {2424-2436},
    year = {2002},
    month = {09},
    issn = {0021-8979},
    doi = {10.1063/1.1497462},
    url = {https://doi.org/10.1063/1.1497462},}

@article{Leif,
    author = {Pettersson, Leif A. A. and Roman, Lucimara S. and Ingan{\"a}s, Olle},
    title = {Modeling photocurrent action spectra of photovoltaic devices based on organic thin films},
    journal = {Journal of Applied Physics},
    volume = {86},
    number = {1},
    pages = {487-496},
    year = {1999},
    month = {07},
    issn = {0021-8979},
    doi = {10.1063/1.370757},
    url = {https://doi.org/10.1063/1.370757},}

@article{Fauchet:89,
author = {P. M. Fauchet and D. Hulin},
journal = {J. Opt. Soc. Am. B},
number = {5},
pages = {1024--1029},
publisher = {Optica Publishing Group},
title = {Ultrafast carrier relaxation in hydrogenated amorphous silicon},
volume = {6},
month = {May},
year = {1989},
url = {https://opg.optica.org/josab/abstract.cfm?URI=josab-6-5-1024},
doi = {10.1364/JOSAB.6.001024},}

@book{Lucarini_Peiponen_Saarinen_Vartiainen_2005b, 
address={Berlin, Heidelberg}, 
title={Kramers-Kronig relations in Optical Materials Research}, 
publisher={Springer-Verlag Berlin Heidelberg}, 
author={Lucarini, Valerio and Peiponen, Kai-Erik and Saarinen, Jarkko J. and Vartiainen, Erik M.}, 
year={2005}}

@article{ohta1988comparison,
  title={Comparison among Several Numerical Integration Methods for Kramers-Kronig Transformation},
  author={Ohta, K. and Ishida, H.},
  journal={Applied Spectroscopy},
  volume={42},
  number={6},
  pages={952--957},
  year={1988},
  publisher={SAGE Publications},
  doi={10.1366/0003702884430380}
}

@article{Esser1,
  title = {Ultrafast recombination and trapping in amorphous silicon},
  author = {Esser, A. and Seibert, K. and Kurz, H. and Parsons, G. N. and Wang, C. and Davidson, B. N. and Lucovsky, G. and Nemanich, R. J.},
  journal = {Phys. Rev. B},
  volume = {41},
  issue = {5},
  pages = {2879--2884},
  numpages = {0},
  year = {1990},
  month = {Feb},
  publisher = {American Physical Society},
  doi = {10.1103/PhysRevB.41.2879},
  url = {https://link.aps.org/doi/10.1103/PhysRevB.41.2879}}

@article{Esser2,
  title = {Transport properties of optically generated free carriers in hydrogenated amorphous silicon in the femtosecond time regime},
  author = {Esser, A. and Heesel, H. and Kurz, H. and Wang, C. and Parsons, G. N. and Lucovsky, G.},
  journal = {Phys. Rev. B},
  volume = {47},
  issue = {7},
  pages = {3593--3597},
  numpages = {0},
  year = {1993},
  month = {Feb},
  publisher = {American Physical Society},
  doi = {10.1103/PhysRevB.47.3593},
  url = {https://link.aps.org/doi/10.1103/PhysRevB.47.3593}}

@article{Esser3,
    author = {Esser, A. and Heesel, H. and Kurz, H. and Wang, C. and Parsons, G. N. and Lucovsky, G.},
    title = {Femtosecond spectroscopic study of ultrafast carrier relaxation in hydrogenated amorphous silicon a-Si:H},
    journal = {Journal of Applied Physics},
    volume = {73},
    number = {3},
    pages = {1235-1239},
    year = {1993},
    month = {02},
    issn = {0021-8979},
    doi = {10.1063/1.353263},
    url = {https://doi.org/10.1063/1.353263},}

@article{Scholz,
author = {Scholz, Mirko and Bablich, Andreas and Kienitz, Paul and Bornemann, Rainer and Bol{\'\i}var, Peter Haring and Lenzer, Thomas and Oum, Kawon},
title = {Ultrafast Carrier Recombination and Transient Lattice Temperature Changes in 25 nm Thin Hydrogenated Amorphous Silicon Films},
journal = {ACS Applied Electronic Materials},
volume = {1},
number = {11},
pages = {2396-2405},
year = {2019},
doi = {10.1021/acsaelm.9b00558},
URL = {https://doi.org/10.1021/acsaelm.9b00558},}

@article{Siedah_paper,
    author = {Hall, Siedah J. and Budden, Peter J. and Zats, Anne and Sfeir, Matthew Y.},
    title = {Optimizing the sensitivity of high repetition rate broadband transient optical spectroscopy with modified shot-to-shot detection},
    journal = {Review of Scientific Instruments},
    volume = {94},
    number = {4},
    pages = {043005},
    year = {2023},
    month = {04},
    issn = {0034-6748},
    doi = {10.1063/5.0143355},
    url = {https://doi.org/10.1063/5.0143355},}

@article{PhysRevLett.57.2438,
  title = {Initial Stages of Trapping in $a$-Si:H Observed by Femtosecond Spectroscopy},
  author = {Fauchet, P. M. and Hulin, D. and Migus, A. and Antonetti, A. and Kolodzey, J. and Wagner, S.},
  journal = {Phys. Rev. Lett.},
  volume = {57},
  issue = {19},
  pages = {2438--2441},
  numpages = {0},
  year = {1986},
  month = {Nov},
  publisher = {American Physical Society},
  doi = {10.1103/PhysRevLett.57.2438},
  url = {https://link.aps.org/doi/10.1103/PhysRevLett.57.2438}
}

@article{Pierce,
  title = {Electronic Structure of Amorphous Si from Photoemission and Optical Studies},
  author = {Pierce, D. T. and Spicer, W. E.},
  journal = {Phys. Rev. B},
  volume = {5},
  issue = {8},
  pages = {3017--3029},
  numpages = {0},
  year = {1972},
  month = {Apr},
  publisher = {American Physical Society},
  doi = {10.1103/PhysRevB.5.3017},
  url = {https://link.aps.org/doi/10.1103/PhysRevB.5.3017}
}

@ARTICLE{Liao2017-fo,
  title     = "Photo-excited hot carrier dynamics in hydrogenated amorphous
               silicon imaged by {4D} electron microscopy",
  author    = "Liao, Bolin and Najafi, Ebrahim and Li, Heng and Minnich, Austin
               J and Zewail, Ahmed H",
  journal   = "Nat. Nanotechnol.",
  publisher = "Springer Science and Business Media LLC",
  volume    =  12,
  number    =  9,
  pages     = "871--876",
  month     =  sep,
  year      =  2017,}

@article{Oleary1,
    author = {O’Leary, Stephen K. and Malik, Saad M.},
    title = {A simplified joint density of states analysis of hydrogenated amorphous silicon},
    journal = {Journal of Applied Physics},
    volume = {92},
    number = {8},
    pages = {4276-4282},
    year = {2002},
    month = {10},
    issn = {0021-8979},
    doi = {10.1063/1.1504174},
    url = {https://doi.org/10.1063/1.1504174},}

@article{Tanguy_asi,
    author = {Tanguy, C. and Hulin, D. and Mourchid, A. and Fauchet, P. M. and Wagner, S.},
    title = {Free-carrier and temperature effects in amorphous silicon thin films},
    journal = {Applied Physics Letters},
    volume = {53},
    number = {10},
    pages = {880-882},
    year = {1988},
    month = {09},
    issn = {0003-6951},
    doi = {10.1063/1.100102},
    url = {https://doi.org/10.1063/1.100102},}

@article{PhysRevB.5.594,
  title = {Toward a Unified Theory of Urbach's Rule and Exponential Absorption Edges},
  author = {Dow, John D. and Redfield, David},
  journal = {Phys. Rev. B},
  volume = {5},
  issue = {2},
  pages = {594--610},
  numpages = {0},
  year = {1972},
  month = {Jan},
  publisher = {American Physical Society},
  doi = {10.1103/PhysRevB.5.594},
  url = {https://link.aps.org/doi/10.1103/PhysRevB.5.594}
}

@article{PRXEnergy.1.023008,
  title = {Generalized Method to Extract Carrier Diffusion Length from Photoconductivity Transients: Cases of ${\mathrm{BiVO}}_{4}$, Halide Perovskites, and Amorphous and Crystalline Silicon},
  author = {Schleuning, Markus and K\"olbach, Moritz and Abdi, Fatwa F. and Schwarzburg, Klaus and Stolterfoht, Martin and Eichberger, Rainer and van de Krol, Roel and Friedrich, Dennis and Hempel, Hannes},
  journal = {PRX Energy},
  volume = {1},
  issue = {2},
  pages = {023008},
  numpages = {13},
  year = {2022},
  month = {Sep},
  publisher = {American Physical Society},
  doi = {10.1103/PRXEnergy.1.023008},
  url = {https://link.aps.org/doi/10.1103/PRXEnergy.1.023008}}

@article{10.1063/1.363888,
    author = {Sakata, I. and Yamanaka, M. and Sekigawa, T.},
    title = {Relationship between carrier diffusion lengths and defect density in hydrogenated amorphous silicon},
    journal = {Journal of Applied Physics},
    volume = {81},
    number = {3},
    pages = {1323-1330},
    year = {1997},
    month = {02},
    issn = {0021-8979},
    doi = {10.1063/1.363888},
    url = {https://doi.org/10.1063/1.363888},
}

@article{10.1063/1.331545,
    author = {Hack, M. and McGill, J. and Czubatyj, W. and Singh, R. and Shur, M. and Madan, A.},
    title = {Minority‐carrier diffusion lengths in amorphous silicon‐based alloys},
    journal = {Journal of Applied Physics},
    volume = {53},
    number = {9},
    pages = {6270-6275},
    year = {1982},
    month = {09},
    issn = {0021-8979},
    doi = {10.1063/1.331545},
    url = {https://doi.org/10.1063/1.331545},
}

@article{PhysRevApplied.11.064039,
  title = {Redefining the Mobility Edge in Thin-Film Transistors},
  author = {Wang, Xiao and Register, Leonard F. and Dodabalapur, Ananth},
  journal = {Phys. Rev. Appl.},
  volume = {11},
  issue = {6},
  pages = {064039},
  numpages = {13},
  year = {2019},
  month = {Jun},
  publisher = {American Physical Society},
  doi = {10.1103/PhysRevApplied.11.064039},
  url = {https://link.aps.org/doi/10.1103/PhysRevApplied.11.064039}
}

@article{Comber,
  title = {Electronic Transport in Amorphous Silicon Films},
  author = {Le Comber, P. G. and Spear, W. E.},
  journal = {Phys. Rev. Lett.},
  volume = {25},
  issue = {8},
  pages = {509--511},
  numpages = {0},
  year = {1970},
  month = {Aug},
  publisher = {American Physical Society},
  doi = {10.1103/PhysRevLett.25.509},
  url = {https://link.aps.org/doi/10.1103/PhysRevLett.25.509}
}

@article{fauchet1992properties,
  title={The properties of free carriers in amorphous silicon},
  author={Fauchet, P.M. and Hulin, D. and Vanderhaghen, R. and Mourchid, A. and Nighan Jr., W.L.},
  journal={Journal of Non-Crystalline Solids},
  volume={141},
  pages={76--81},
  year={1992},
  publisher={Elsevier},
  doi={10.1016/S0022-3093(05)80521-6}
}

@article{PIA_frost,
  title = {Photoinduced absorption spectra in $a$-Ge: H and $a$-Si: H},
  author = {Pfost, D. and Liu, Hsiang-na and Vardeny, Z. and Tauc, J.},
  journal = {Phys. Rev. B},
  volume = {30},
  issue = {2},
  pages = {1083(R)--1086(R)},
  numpages = {0},
  year = {1984},
  month = {Jul},
  publisher = {American Physical Society},
  doi = {10.1103/PhysRevB.30.1083},
  url = {https://link.aps.org/doi/10.1103/PhysRevB.30.1083}
}

@article{PIA_crandall,
  title = {Band-Tail Absorption in Hydrogenated Amorphous Silicon},
  author = {Crandall, Richard S.},
  journal = {Phys. Rev. Lett.},
  volume = {44},
  issue = {11},
  pages = {749--752},
  numpages = {0},
  year = {1980},
  month = {Mar},
  publisher = {American Physical Society},
  doi = {10.1103/PhysRevLett.44.749},
  url = {https://link.aps.org/doi/10.1103/PhysRevLett.44.749}
}

@article{Wong2021,
  author  = {Joeson Wong and Stefan T. Omelchenko and Harry A. Atwater},
  title   = {Impact of Semiconductor Band Tails and Band Filling on Photovoltaic Efficiency Limits},
  journal = {ACS Energy Letters},
  year    = {2021},
  volume  = {6},
  number  = {1},
  pages   = {52-57},
  doi     = {10.1021/acsenergylett.0c02362},
  url     = {https://doi.org}
}

@article{Cody1981,
  title = {Disorder and the Optical-Absorption Edge of Hydrogenated Amorphous Silicon},
  author = {Cody, G. D. and Tiedje, T. and Abeles, B. and Brooks, B. and Goldstein, Y.},
  journal = {Phys. Rev. Lett.},
  volume = {47},
  issue = {20},
  pages = {1480--1483},
  numpages = {0},
  year = {1981},
  month = {Nov},
  publisher = {American Physical Society},
  doi = {10.1103/PhysRevLett.47.1480},
  url = {https://link.aps.org/doi/10.1103/PhysRevLett.47.1480}
}

@article{10.1063/1.343263,
    author = {Park, Jin Seok and Han, Min Koo},
    title = {Effects of operating temperature on optical-absorption coefficient and optical band gap of hydrogenated amorphous silicon},
    journal = {Journal of Applied Physics},
    volume = {65},
    number = {11},
    pages = {4456-4458},
    year = {1989},
    month = {06},
    issn = {0021-8979},
    doi = {10.1063/1.343263},
    url = {https://doi.org/10.1063/1.343263}

}

@article{10.1063/1.98005,
    author = {Silver, M. and Winborne, G. and Adler, D. and Cannella, V.},
    title = {Electron mobility in hydrogenated amorphous silicon under single and double injection},
    journal = {Applied Physics Letters},
    volume = {50},
    number = {15},
    pages = {983-985},
    year = {1987},
    month = {04},
    issn = {0003-6951},
    doi = {10.1063/1.98005},
    url = {https://doi.org/10.1063/1.98005}
}

@INPROCEEDINGS{111880,
  author={Liu, J.Z. and Li, X. and Roca i Cabarrocas, P. and Conde, J.P. and Maruyama, A. and Park, H. and Wagner, S. and Delahoy, A.E.},
  booktitle={IEEE Conference on Photovoltaic Specialists}, 
  title={Ambipolar diffusion length in a-Si:H(F) and a-Si,Ge:H,F measured with the steady-state photocarrier grating technique}, 
  year={1990},
  volume={},
  number={},
  pages={1606-1609 vol.2},
  doi={10.1109/PVSC.1990.111880}}

@INPROCEEDINGS{4922525,
  author={Min Gu Kang and Sung Ju Tark and Joon Sung Lee and Jeong Chul Lee and Kyung Hoon Yoon and Jinsoo Song and Hee-jin Lim and Donghwan Kim},
  booktitle={2008 33rd IEEE Photovoltaic Specialists Conference}, 
  title={Minority carrier lifetime of silicon wafer passivated by PECVD amorphous silicon layers for silicon heterojunction solar cells}, 
  year={2008},
  volume={},
  number={},
  pages={1-4},
  doi={10.1109/PVSC.2008.4922525}}

@article{Drude_smith,
  title = {Microscopic origin of the Drude-Smith model},
  author = {Cocker, T. L. and Baillie, D. and Buruma, M. and Titova, L. V. and Sydora, R. D. and Marsiglio, F. and Hegmann, F. A.},
  journal = {Phys. Rev. B},
  volume = {96},
  issue = {20},
  pages = {205439},
  numpages = {16},
  year = {2017},
  month = {Nov},
  publisher = {American Physical Society},
  doi = {10.1103/PhysRevB.96.205439},
  url = {https://link.aps.org/doi/10.1103/PhysRevB.96.205439}
}

@book{tompkins2005handbook,
  title     = {Handbook of Ellipsometry},
  author    = {Tompkins, Harland G. and Irene, Eugene A.},
  year      = {2005},
  publisher = {William Andrew Publishing},
  address   = {Norwich},
  isbn      = {978-0-8155-1499-2}
}

@article{Lin2024,
  title = {Carrier Cooling in Lead Halide Perovskites: A Perspective on Hot Carrier Solar Cells},
  author = {Lin, Weihua and Canton, Sophie E. and Zheng, Kaibo and Pullerits, T{\~o}nu},
  journal = {ACS Energy Letters},
  volume = {9},
  number = {1},
  pages = {298--307},
  year = {2024},
  doi = {10.1021/acsenergylett.3c02359},
  url = {https://doi.org/10.1021/acsenergylett.3c02359}
}

@article{Chittick1969,
  title = {The Preparation and Properties of Amorphous Silicon},
  author = {Chittick, R. C. and Alexander, J. H. and Sterling, H. F.},
  journal = {Journal of The Electrochemical Society},
  volume = {116},
  number = {1},
  pages = {77},
  year = {1969},
  doi = {10.1149/1.2411779}
}

@article{Spear1975,
  title = {Substitutional doping of amorphous silicon},
  author = {Spear, W. E. and Le Comber, P. G.},
  journal = {Solid State Communications},
  volume = {17},
  number = {9},
  pages = {1193--1196},
  year = {1975},
  doi = {10.1016/0038-1098(75)90284-7}
}

@article{Stranks2013,
  title = {Electron-Hole Diffusion Lengths Exceeding 1 Micrometer in an Organometal Trihalide Perovskite Absorber},
  author = {Stranks, Samuel D. and Eperon, Giles E. and Grancini, Giulia and Menelaou, Christopher and Alcocer, Marcelo J. P. and Leijtens, Tomas and Herz, Laura M. and Petrozza, Annamaria and Snaith, Henry J.},
  journal = {Science},
  volume = {342},
  number = {6156},
  pages = {341--344},
  year = {2013},
  doi = {10.1126/science.1243982}
}

@article{Zhu2015,
  title = {Charge Carriers in Hybrid Organic-Inorganic Lead Halide Perovskites Might Be Protected as Large Polarons},
  author = {Zhu, X.-Y. and Podzorov, V.},
  journal = {The Journal of Physical Chemistry Letters},
  volume = {6},
  number = {23},
  pages = {4758--4761},
  year = {2015},
  doi = {10.1021/acs.jpclett.5b02462}
}

@article{Miyata2017,
  title = {Large polarons in lead halide perovskites},
  author = {Miyata, Kiyoshi and Meggiolaro, Daniele and Trinh, M. Tuan and Joshi, Prakriti P. and Mosconi, Edoardo and Jones, Skyler C. and De Angelis, Filippo and Zhu, X.-Y.},
  journal = {Science Advances},
  volume = {3},
  number = {8},
  pages = {e1701217},
  year = {2017},
  doi = {10.1126/sciadv.1701217}
}

@article{Eames2015,
  title = {Ionic transport in hybrid lead iodide perovskite solar cells},
  author = {Eames, Christopher and Frost, Jarvist M. and Barnes, Piers R. F. and O'Regan, Brian C. and Walsh, Aron and Islam, M. Saiful},
  journal = {Nature Communications},
  volume = {6},
  number = {1},
  pages = {7497},
  year = {2015},
  doi = {10.1038/ncomms8497}
}

@article{DeWolf2012,
  title = {High-efficiency Silicon Heterojunction Solar Cells: A Review},
  author = {De Wolf, Stefaan and Descoeudres, Antoine and Holman, Zachary C. and Ballif, Christophe},
  journal = {Green},
  volume = {2},
  number = {1},
  pages = {7--24},
  year = {2012},
  doi = {10.1515/green-2011-0018}
}

@article{Yoshikawa2017,
  title = {Silicon heterojunction solar cell with interdigitated back contacts for a photoconversion efficiency over 26\%},
  author = {Yoshikawa, Kunta and Kawasaki, Hayato and Yoshida, Wataru and Irie, Toru and Konishi, Katsunori and Nakano, Kunihiro and Uto, Toshihiko and Adachi, Daisuke and Kanematsu, Masanori and Uzu, Hisashi and Yamamoto, Kenji},
  journal = {Nature Energy},
  volume = {2},
  number = {5},
  pages = {17032},
  year = {2017},
  doi = {10.1038/nenergy.2017.32}
}

@article{Lin2013,
  title = {Amorphous Si Thin Film Based Photocathodes with High Photovoltage for Efficient Hydrogen Production},
  author = {Lin, Yongjing and Battaglia, Corsin and Boccard, Mathieu and Hettick, Mark and Yu, Zhibin and Ballif, Christophe and Ager, Joel W. and Javey, Ali},
  journal = {Nano Letters},
  volume = {13},
  number = {11},
  pages = {5615--5618},
  year = {2013},
  doi = {10.1021/nl403265k}
}

@article{Hu2014,
  title = {Amorphous {TiO$_2$} coatings stabilize {Si}, {GaAs}, and {GaP} photoanodes for efficient water oxidation},
  author = {Hu, Shu and Shaner, Matthew R. and Beardslee, Joseph A. and Lichterman, Michael and Brunschwig, Bruce S. and Lewis, Nathan S.},
  journal = {Science},
  volume = {344},
  number = {6187},
  pages = {1005--1009},
  year = {2014},
  doi = {10.1126/science.1251428}
}

@article{Shcherbakov2015,
  title = {Ultrafast All-Optical Switching with Magnetic Resonances in Nonlinear Dielectric Nanostructures},
  author = {Shcherbakov, Maxim R. and Vabishchevich, Polina P. and Shorokhov, Alexander S. and Chong, Katie E. and Choi, Duk-Yong and Staude, Isabelle and Miroshnichenko, Andrey E. and Neshev, Dragomir N. and Fedyanin, Andrey A. and Kivshar, Yuri S.},
  journal = {Nano Letters},
  volume = {15},
  number = {10},
  pages = {6985--6990},
  year = {2015},
  doi = {10.1021/acs.nanolett.5b02989}
}

@article{Smith2018,
  title = {White-Light Emission from Layered Halide Perovskites},
  author = {Smith, Matthew D. and Karunadasa, Hemamala I.},
  journal = {Accounts of Chemical Research},
  volume = {51},
  number = {3},
  pages = {619--627},
  year = {2018},
  doi = {10.1021/acs.accounts.7b00433}
}

@misc{SupplementalMaterial,
  note = {See Supplemental Material at [URL will be inserted by publisher] for the a-Si:H extended three-temperature model parameters and boundary conditions, the band-filling parameters, the diffusive transport model and Einstein relation, the ellipsometry fit, and the transient data and model results for the 233 nm and 355 nm films}
}

\end{document}